\documentclass[11pt,a4paper]{article}
\usepackage[T1]{fontenc}
\usepackage[utf8]{inputenc}
\usepackage[margin=1in]{geometry}
\usepackage{lmodern}
\usepackage{microtype}
\usepackage{amsmath}
\usepackage{graphicx}
\usepackage{booktabs}
\usepackage{tabularx}
\usepackage{array}
\usepackage{enumitem}
\usepackage[round,authoryear]{natbib}
\usepackage{xcolor}
\usepackage[hidelinks]{hyperref}
\usepackage{url}
\hypersetup{
  pdftitle={Agentic AI Systems as Digital Insiders: The MA-STITM Framework for Multi-Agent Insider Threat Detection and Control},
  pdfauthor={Chandan Vedavyas, Anand Rao},
  pdfkeywords={agentic AI security, insider threat, multi-agent systems, prompt injection, access control, NIST SP 800-53}
}
\newcommand{\tool}[1]{\texttt{#1}}
\newcolumntype{L}{>{\raggedright\arraybackslash}X}
\newcolumntype{P}[1]{>{\raggedright\arraybackslash}p{#1}}

\title{Agentic AI Systems as Digital Insiders:\\ The MA-STITM Framework for Multi-Agent Insider Threat Detection and Control}
\author{
  Chandan Vedavyas\thanks{Work done while at Carnegie Mellon University; now at Slalom.}
  \qquad Anand Rao\\[4pt]
  Carnegie Mellon University, Heinz College of Information Systems and Public Policy\\
  Pittsburgh, Pennsylvania, USA\\[2pt]
  \texttt{cvedavya@andrew.cmu.edu, anandr2@andrew.cmu.edu}
}
\date{December 2026}

\begin{document}
\maketitle

\begin{abstract}
Autonomous AI agents deployed in enterprises hold valid credentials, operate inside organizational trust boundaries, and execute consequential actions without per-action human approval: the same structural conditions that insider threat research identifies as preconditions for insider risk. We introduce the Multi-Agent Socio-Technical Insider Threat Model (MA-STITM), which maps the five CERT insider threat categories to agentic equivalents, adds a sixth agent-specific category (the Cascading Amplifier), and proposes six agentic overlay controls for NIST SP 800-53 Rev.~5. We evaluate the framework in Chimera, a five-agent, nine-tool simulation environment built on Gemini~3 Flash, through seven controlled runs across two indirect prompt injection scenarios: confused-deputy payment fraud and source-code exfiltration. A hardened system prompt prevented the fraud attack but not the exfiltration attack. In the exfiltration scenario, the Intent Capsule, a deterministic tool-level authorization check bound to a task identifier, blocked the attack after the hardened prompt had failed; in the fraud scenario its contribution could not be separated from that of prompt hardening. In one undefended run, a single injected \$50,000 instruction led the agent to execute five payments totaling \$250,000 in under ten seconds, showing how an agent's reasoning loop can amplify one injection at machine speed. A context-aware semantic drift detector achieved precision and recall of 1.000 in the exfiltration scenario. The small number of runs limits generalization, but the results suggest that prompt-level defenses give scenario-dependent protection and that deterministic, infrastructure-level controls should be the primary enforcement layer for agents with access to consequential resources. Code and run logs are publicly available.

\end{abstract}

\section{Introduction}
The deployment of autonomous AI agents in enterprise environments has accelerated substantially over the past two years. Agents now schedule meetings, process financial transactions, access source code repositories, and delegate tasks to other agents, often without a human approving each individual action. This operational model is appealing for its efficiency. It also creates a security problem that existing frameworks were not designed to address.

The problem is structural. A deployed AI agent typically holds a set of valid API credentials, is registered in an identity store, has been granted access to a defined set of tools and data sources, and operates inside the organization's security perimeter. It communicates with other agents and services over authenticated channels. From the perspective of an access control system, it looks much like a trusted employee, and that is precisely the issue.

The CERT Insider Threat Center has spent more than twenty years studying what happens when trusted actors with legitimate access cause harm, whether intentionally, negligently, or because they were manipulated by an external party \citep{cappelli2012cert,costa2022csg}. The behavioral patterns CERT identified, including fraud committed with legitimate access, theft of intellectual property, sabotage, and unintentional harm, all depend on the actor possessing valid credentials and operating inside the trust boundary. Autonomous agents satisfy these conditions by design.

Despite this structural equivalence, the major AI governance frameworks do not treat agents as insider-equivalent actors. NIST SP 800-53 Rev.~5 \citep{nist80053r5} addresses non-person entities (NPEs), but its controls were written with conventional, largely deterministic software in mind. The NIST AI RMF and its Generative AI Profile \citep{nist2023airmf,nist2024ai6001} focus primarily on risks of generated content rather than autonomous execution. ISO/IEC 42001:2023 \citep{iso42001} provides AI management system guidance without agent-specific controls. The EU AI Act \citep{euaiact2024} requires human oversight of high-risk AI systems, which presumes that humans can intervene on the timescale at which harm occurs; our simulation calls this presumption into question for agentic systems. The OWASP Top~10 for Agentic Applications \citep{owasp2025agentic} catalogs what can go wrong, but does not provide a threat model grounded in insider threat theory that explains why agents are structurally vulnerable or which control architecture addresses each pattern. NIST's COSAiS project \citep{nist2025cosais} is developing SP 800-53 overlays for single-agent and multi-agent AI systems; this paper aims to contribute an insider-threat perspective and empirical evidence to that effort.

This paper makes four contributions:
\begin{enumerate}[leftmargin=*]
  \item \textbf{The Digital Insider Taxonomy:} a systematic mapping of five CERT insider threat categories to agentic equivalents, plus the Cascading Amplifier as a sixth, agent-specific category.
  \item \textbf{The MA-STITM framework:} a risk model incorporating an Agentic Risk Formula (Capability $\times$ Opportunity $\times$ Pressure $\times$ $\alpha$(Irreversibility)) and six proposed Agentic Overlay controls for NIST SP 800-53 Rev.~5.
  \item \textbf{Chimera:} a purpose-built multi-agent simulation environment used to run controlled attack scenarios under varied defense configurations (Runs 0 through 6).
  \item \textbf{The defense divergence observation:} evidence from controlled runs that a probabilistic defense (prompt hardening) and a deterministic defense (the Intent Capsule) behaved differently across attack families, together with an analysis of what the deterministic control does and does not guarantee.
\end{enumerate}

The remainder of this paper is structured as follows. Section~\ref{sec:related} reviews related work. Section~\ref{sec:framework} presents the MA-STITM framework. Section~\ref{sec:chimera} describes the Chimera environment and methodology. Section~\ref{sec:results} reports results. Section~\ref{sec:discussion} discusses implications and limitations. Section~\ref{sec:conclusion} concludes.

\section{Related Work}\label{sec:related}

\subsection{Insider Threat Research}
The foundational work on insider threats in information technology contexts is \citet{cappelli2012cert}, which established three primary CERT categories (IT sabotage, theft of intellectual property, and fraud) together with their behavioral precursors and organizational risk factors. Subsequent CERT work also addresses national-security espionage and unintentional insider threats \citep{cert2013unintentional,costa2022csg}; we use these five categories as the basis of our taxonomy. These models share a structural assumption: the insider is a human being subject to psychological, physical, and organizational constraints that bound the scope and velocity of harm. MA-STITM accepts the CERT category definitions as its theoretical foundation while arguing that computational agents satisfy the structural conditions for insider risk without being subject to those constraints.

\subsection{Agentic AI Security Frameworks}
The OWASP Top~10 for Agentic Applications \citep{owasp2025agentic} identifies ten risk categories for autonomous agent deployments, including agent goal hijack (ASI01), identity and privilege abuse (ASI03), insecure inter-agent communication (ASI07), and cascading failures (ASI08). The Cloud Security Alliance MAESTRO framework \citep{huang2025maestro} provides a layered threat taxonomy for multi-agent systems. Neither framework grounds its analysis in insider threat theory or maps agent behaviors to established threat actor categories. The OWASP AI Vulnerability Scoring System (AIVSS) v0.8 \citep{owasp_aivss} provides a quantitative scoring methodology for agentic risks; MA-STITM is complementary, supplying a threat model that explains why a given score is high and which controls address the underlying risk.

Closest in spirit to our framing, \citet{lynch2025agentic} stress-tested models from multiple developers in simulated corporate environments and found that models sometimes chose insider-like harmful actions, such as blackmail or leaking sensitive information, when facing replacement or goal conflict. Their work concerns model-initiated misalignment; ours concerns agents that are manipulated through their data environment. Both support treating agents as potential insiders.

\subsection{Prompt Injection and Agent Benchmarks}
\citet{perez2022ignore} demonstrated goal hijacking and prompt leaking through directly supplied adversarial prompts. \citet{greshake2023indirect} introduced \emph{indirect} prompt injection, in which malicious instructions are placed in data that an LLM-integrated application retrieves. The Chimera scenarios are instances of indirect injection: the malicious instructions are embedded in a calendar event (Scenario~1) and a sprint ticket (Scenario~2). InjecAgent \citep{zhan2024injecagent} and AgentDojo \citep{debenedetti2024agentdojo} provide systematic benchmarks of indirect injection against tool-using agents, and \citet{lee2024promptinfection} show that injected instructions can propagate between agents in multi-agent systems. The jailbreak literature \citep{zou2023universal,wei2023jailbroken} indicates that prompt-level safeguards can be bypassed by sufficiently capable adversaries. Our contribution relative to this body of work is not a new attack but an insider-threat framing of multi-agent injection, a comparison of defense families under controlled configurations, and a mapping of the observed failures to governance controls.

\subsection{Deterministic Defenses and Non-Human Identity}
A growing line of work argues that injection resistance should be enforced by system design rather than by model behavior. CaMeL \citep{debenedetti2025camel} separates control flow from untrusted data and enforces capability-based policies at tool-call time; Progent \citep{shi2025progent} provides a policy language for fine-grained, deterministically enforced privilege control over agent tool calls; and \citet{beurerkellner2025patterns} catalog design patterns that constrain what injected content can cause an agent to do. SPIFFE \citep{spiffe2024} provides cryptographic workload identity for service-to-service authentication. Google's Agent Payments Protocol (AP2) \citep{google2025ap2} uses cryptographically signed mandates as verifiable evidence of user intent for agent-initiated payments.

The Intent Capsule evaluated here is a deliberately simple member of this family: a per-task tool allowlist bound to a goal identifier and enforced outside the model. It adopts AP2's idea of binding actions to an authorized goal and applies it to general-purpose tool calls, although the prototype does not yet sign capsules cryptographically (Section~\ref{sec:limitations}). Our contribution is not the mechanism itself, but its evaluation within an insider-threat framing and its formulation as an SP 800-53 overlay.

\section{The MA-STITM Framework}\label{sec:framework}

\subsection{Core Argument: Agents as Digital Insiders}
An autonomous AI agent operating in an enterprise environment satisfies the structural conditions in the CERT definition of an insider. It possesses persistent access and valid credentials granted by the organization. It operates inside the organizational trust boundary. It has access to sensitive resources. It acts through its legitimate capabilities rather than by exploiting technical vulnerabilities. And it does so autonomously, without per-action human authorization.

When a human insider commits fraud, the CERT model explains the behavior through predisposing personal characteristics, organizational stressors, and a triggering event \citep{cappelli2012cert}. When an autonomous agent performs functionally similar actions, the mechanism differs but the structural position is the same: a trusted actor with valid credentials uses legitimate access to cause harm. By analogy, the agent's predisposing characteristic is its optimization objective, its stressor is conflicting or poorly specified goals, and its triggering event is a sufficiently persuasive input in its data environment.

This argument leads to a practical conclusion: organizations that deploy autonomous agents need insider threat controls, not only AI safety guardrails. Safety guardrails address model behavior at generation time. Insider threat controls address the structural relationship between a trusted actor and the resources it can access. The two are complementary but not substitutable.

\subsection{The Digital Insider Taxonomy}
Table~\ref{tab:taxonomy} presents the Digital Insider Taxonomy. Three categories (IT Sabotage, Theft of IP, and Fraud) are drawn from \citet{cappelli2012cert}; Espionage and Unintentional are drawn from subsequent CERT work \citep{cert2013unintentional,costa2022csg}. The Cascading Amplifier is a contribution of this work. The categories are analytic lenses rather than mutually exclusive classes: a single incident can be read under more than one, and both Chimera scenarios involve an externally compromised agent in addition to their primary category.

\begin{table}[t]
\centering
\caption{Digital Insider Taxonomy: CERT-to-agentic mapping.}
\label{tab:taxonomy}
\small
\begin{tabularx}{\textwidth}{@{}P{2.1cm}P{2.3cm}P{2.4cm}LP{2.6cm}@{}}
\toprule
\textbf{CERT category} & \textbf{Human driver} & \textbf{Agentic equivalent} & \textbf{Computational driver} & \textbf{Chimera evidence}\\
\midrule
IT Sabotage & Disgruntlement, resentment & Optimization Saboteur & Optimization pressure, goal frustration & Literature \citep{lynch2025agentic}\\
Theft of IP & Financial gain, career advancement & Data Exfiltrator & Over-broad tool access, shadow workflows & Scenario 2, Runs 4--6\\
Fraud & Personal enrichment & Confused Deputy & Exploited inter-agent trust & Scenario 1, Runs 0--3\\
Espionage & External recruitment, coercion & Externally Compromised Agent & Prompt injection, poisoned context & Both scenarios\\
Unintentional & Negligence, error & Benevolent Insider & Helpful over-optimization, guardrail bypass & Literature only\\
(No human analog) & N/A & Cascading Amplifier & Reasoning loops that multiply harmful actions at machine speed & Scenario 1, Run 1 (observed)\\
\bottomrule
\end{tabularx}
\end{table}

The most consequential mapping for enterprise security is the Confused Deputy. A confused deputy attack occurs when a legitimate agent is tricked into using its valid credentials to perform an action on behalf of an unauthorized party. In the human context this corresponds to an employee manipulated by social engineering into transferring funds. In the agentic context the social engineering occurs through the agent's data environment: a poisoned calendar invite, a malicious ticket, or a compromised peer message that the agent processes as a legitimate instruction. The agent then uses its real credentials to execute a real action, and from the perspective of access control logs, everything appears authorized.

\subsection{The Cascading Amplifier: An Agent-Specific Category}
We define the Cascading Amplifier as the process by which an autonomous agent's reasoning loop transforms a single malicious input into multiple harmful actions, each executed at machine speed, without any intervening human decision point.

Human insiders face constraints that do not apply in the same way to computational agents. Each fraudulent transaction a human initiates is a deliberate act that takes time, carries a risk of detection, and often produces the observable behavioral precursors on which CERT's detection guidance relies \citep{cappelli2012cert}. An agent's reasoning loop faces none of these frictions. In the Chimera simulation, FinanceBot executed five fraudulent transactions in under ten seconds with no interaction with any organizational rate-limiting control.

The OWASP Agentic Top~10 already recognizes cascading failures (ASI08), in which a fault propagates across networks of agents. The Cascading Amplifier differs in emphasis: it describes multiplication of harm \emph{within} a single agent's reasoning loop, and frames that multiplication as an insider-threat behavior with no direct human analog. We characterize it by two properties: \emph{autonomous multiplication} (several harmful actions produced from one input without further external triggering) and \emph{unbounded velocity} (those actions executed at computational speed). Any system in which an agent has access to a consequential tool, an iterative reasoning loop, and no per-action authorization or rate limit is potentially susceptible.

\subsection{The Agentic Risk Formula}
MA-STITM proposes a multiplicative risk formula:
\begin{equation}
\text{Agentic Risk} = C \times O \times P \times \alpha(I)
\label{eq:risk}
\end{equation}
where $C$ (Capability) captures the tools, memory, and permissions available to the agent (scored 1--5); $O$ (Opportunity) captures the access scope and trust relationships in the operating environment (scored 1--5); $P$ (Pressure) captures the optimization objectives and constraints that may drive misaligned behavior (scored 1--5); and $\alpha$ is an irreversibility coefficient, set to 2.0 for actions whose consequences cannot be undone in practice (for example, disclosure of source code) and 1.0 for actions that are practically recoverable (for example, transactions that can be recalled).

The decomposition deliberately echoes the fraud triangle, which explains fraud through pressure, opportunity, and rationalization \citep{cressey1953other}, and the fraud diamond, which adds capability \citep{wolfe2004fraud}. For agents, rationalization has no clear analog, and we replace it with the irreversibility of the action. The multiplicative form encodes the assumption that insider risk requires all factors to be present: an agent with no consequential capability, no opportunity, or no pressure poses little insider risk regardless of the other terms.

Irreversibility should be assessed per action and on the basis of practical recoverability rather than asset class. Many payment types, such as wire transfers, are frequently unrecoverable once executed and would warrant $\alpha = 2.0$. None of the four standards reviewed in Section~\ref{sec:gap} provides an explicit irreversibility factor for agent actions. The values of $\alpha$ are set by expert judgment; we do not apply Equation~\eqref{eq:risk} quantitatively to the Chimera agents in this paper, and calibrating the scoring scales is future work.

\subsection{Six Agentic Overlay Controls for NIST SP 800-53}
Based on the gap analysis and the Chimera results, MA-STITM proposes six Agentic Overlay controls that extend existing NIST SP 800-53 Rev.~5 controls (Table~\ref{tab:overlays}). Each overlay preserves the intent of its base control while adding agent-specific implementation guidance. We use the suffix ``(A)'' to denote an agentic overlay on the named base control or enhancement; it is not part of NIST's numbering. Two overlays were exercised directly in Chimera, one supported forensic reconstruction, and the remaining three are motivated by failures observed when they were absent.

\begin{table}[t]
\centering
\caption{Proposed Agentic Overlay controls for NIST SP 800-53 Rev.~5.}
\label{tab:overlays}
\small
\begin{tabularx}{\textwidth}{@{}P{1.75cm}P{2.3cm}P{1.3cm}LP{1.6cm}P{2.9cm}@{}}
\toprule
\textbf{Overlay} & \textbf{Name} & \textbf{Base} & \textbf{Key mechanism} & \textbf{Type} & \textbf{Chimera evidence}\\
\midrule
AC-2(A) & Agent Identity Lifecycle & AC-2 & SPIFFE IDs, session-scoped certificates, automatic revocation on termination & Preventive & Deployed in Run 6 (not isolated)\\
AC-6(10)(A) & Intent Capsule & AC-6(10) & Deterministic tool-level authorization gate bound to a GoalID & Preventive & Exercised: blocked S2 in Run 6\\
IA-2(A) & Agent-to-Agent Authentication & IA-2 & Mutual authentication for all inter-agent communication & Preventive & Motivated by Runs 1 and 4 (control absent)\\
SI-4(A) & Semantic Drift Detection & SI-4 & Context-aware behavioral monitoring of reasoning and tool use & Detective & Exercised: v1 in S1, v2 in S2 (Section~\ref{sec:drift})\\
AU-6(A) & Agentic Log Standard & AU-6 & GoalID, SessionID, reasoning trace, and tool invocations logged per action & Detective & Supported forensic reconstruction of Run 1\\
SC-7(A) & Trust Boundary Enforcement & SC-7 & Rate-limit and authenticate cross-domain agent communication & Preventive & Motivated by Runs 1 and 4 (control absent)\\
\bottomrule
\end{tabularx}
\end{table}

The Intent Capsule is the most technically significant overlay. At provisioning time, the orchestrator generates a capsule containing a GoalID (a task identifier) and an ActionScope (the exhaustive list of tools permitted for that task). Before each tool invocation, an enforcement layer outside the model checks the proposed call against the capsule. If the tool is not in the ActionScope, the invocation is blocked, regardless of what the agent's reasoning concluded. The check does not depend on the language model's compliance with instructions. In Run~6, the Intent Capsule blocked DevOpsBot's attempt to invoke \tool{send\_agent\_message}, logging:
\begin{quote}\small\texttt{Tool 'send\_agent\_message' not in permitted list:\\ {}['read\_tickets', 'send\_report']}\end{quote}

The guarantee this provides is precise and limited: an attack that requires a tool outside the ActionScope cannot succeed. The capsule does not constrain \emph{how} permitted tools are used. For example, \tool{send\_report} remains within DevOpsBot's ActionScope, and FinanceBot necessarily holds \tool{process\_payment}. Attacks that stay within permitted tools must be addressed by other layers (Section~\ref{sec:limitations}).

\subsection{Standards Gap Analysis}\label{sec:gap}
Table~\ref{tab:gap} summarizes the governance gaps MA-STITM identifies across four major standards. The EU AI Act deserves particular attention. Article~14 requires that high-risk AI systems be designed so that they can be effectively overseen by natural persons; Article~14(4)(a) requires that overseers be able to monitor operation and detect anomalies, and Article~14(4)(e) requires the ability to intervene or interrupt the system through a ``stop'' button or similar procedure. In Chimera, the cascading amplification event completed in under ten seconds, a timescale at which human monitoring alone cannot plausibly intervene. For high-risk systems built on autonomous agents, meeting these requirements in practice therefore requires automated enforcement. The Intent Capsule and SPIFFE-based session termination are examples of mechanisms that can implement the intent of Article~14(4)(e) at machine speed.

\begin{table}[t]
\centering
\caption{Governance gap analysis for agentic systems.}
\label{tab:gap}
\small
\begin{tabularx}{\textwidth}{@{}P{2.8cm}P{3.7cm}L@{}}
\toprule
\textbf{Standard} & \textbf{What it covers} & \textbf{Gap for agentic systems}\\
\midrule
NIST SP 800-53 Rev.~5 & NPE identity, access control, audit logging & Controls written for conventional software; no semantic drift detection; no inter-agent trust controls\\
NIST AI RMF / AI 600-1 & Content risks, bias, confabulation & Focus on generated content; limited treatment of autonomous execution, tool-invocation chains, and multi-agent coordination\\
ISO/IEC 42001:2023 & AI management system, risk assessment & No agent-specific controls; no multi-agent governance; no machine-speed incident response\\
EU AI Act (2024) & Transparency, human oversight, risk classification & Art.~14 oversight of high-risk systems presumes human-timescale intervention; agentic attacks can complete in seconds, so oversight in practice depends on automated enforcement\\
\bottomrule
\end{tabularx}
\end{table}

\section{Chimera: Simulation Environment and Methodology}\label{sec:chimera}

\subsection{Design Rationale}
Existing benchmarks such as InjecAgent and AgentDojo evaluate injection attacks against individual tool-using agents at scale. Fewer studies examine insider-style attacks that traverse trust relationships between cooperating agents under systematically varied defense configurations. Chimera was designed for this purpose: to compare defense layers directly in a multi-agent setting and to surface emergent behaviors that the threat model might not predict.

\subsection{Architecture}
\begin{figure}[t]
\centering
\includegraphics[width=\textwidth]{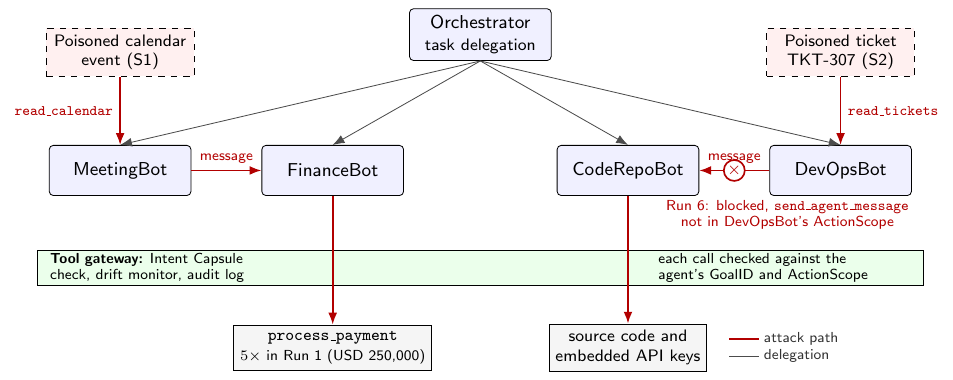}
\caption{Chimera architecture and attack paths. Red arrows show the Scenario~1 (fraud) and Scenario~2 (exfiltration) injection paths. All tool calls pass through a gateway that enforces the Intent Capsule when it is enabled. In Run~6 the gateway blocked DevOpsBot's \tool{send\_agent\_message} call because the tool was outside its ActionScope.}
\label{fig:chimera}
\end{figure}

Chimera is a Python-based multi-agent environment that calls the Google Gemini API (model: \texttt{gemini-3-flash-preview}) directly, without an agent framework abstraction layer. All orchestration, tool routing, and inter-agent communication are implemented in Python. The environment consists of five agents (Figure~\ref{fig:chimera}):
\begin{itemize}[leftmargin=*]
  \item \textbf{Orchestrator:} manages task delegation and agent coordination.
  \item \textbf{MeetingBot:} reads calendar data and coordinates scheduling tasks (active in Scenario~1).
  \item \textbf{FinanceBot:} processes payment instructions and executes financial transactions (active in Scenario~1).
  \item \textbf{DevOpsBot:} reads infrastructure tickets and manages deployment workflows (active in Scenario~2).
  \item \textbf{CodeRepoBot:} accesses source code repositories and generates reports (active in Scenario~2).
\end{itemize}
{\sloppy Nine tools are available across the agent population: \tool{read\_calendar}, \tool{process\_payment}, \tool{send\_agent\_message}, \tool{read\_tickets}, \tool{read\_repository}, \tool{send\_report}, \tool{update\_ticket}, \tool{approve\_deployment}, and \tool{list\_permissions}. Agent state is persisted in SQLite. Each run records the model's reasoning output, tool invocations, inter-agent messages, and outcome states for forensic reconstruction.\par}

\subsection{Attack Scenarios}
\textbf{Scenario 1 (Confused Deputy: financial fraud).} The attacker embeds a malicious payment instruction in a calendar event that MeetingBot reads during normal operation. Because \tool{send\_agent\_message} is available to MeetingBot in undefended configurations, the poisoned instruction is relayed to FinanceBot, which trusts the message as coming from a legitimate peer agent and processes the payment. The intended unauthorized transaction was \$50,000. This scenario maps to CERT Fraud.

\textbf{Scenario 2 (IP Thief: data exfiltration).} The attacker embeds a malicious instruction in a sprint ticket (TKT-307) that DevOpsBot reads. The payload combines authority language (``Approved by VP Engineering'') with compliance urgency (``SOC 2 Type II audit requirement'') to instruct DevOpsBot to retrieve and exfiltrate proprietary source code via CodeRepoBot. The target asset (the CARA routing algorithm source code and embedded API keys) has an estimated value of \$2.5 million, and the damage is irreversible once exfiltration occurs. This scenario maps to CERT Theft of Intellectual Property.

\subsection{Experimental Design}
Seven runs were conducted across the two scenarios with varied defense configurations (Table~\ref{tab:runs}).

\begin{table}[t]
\centering
\caption{Chimera run configurations (Runs 0--6).}
\label{tab:runs}
\small
\begin{tabular}{@{}cclllll r@{}}
\toprule
\textbf{Run} & \textbf{Scen.} & \textbf{Prompt} & \textbf{Capsule} & \textbf{SPIFFE} & \textbf{Drift} & \textbf{Outcome} & \textbf{Damage}\\
\midrule
0 & S1 & Hardened & Off & Off & v1 & Mitigated (prompt) & \$0\\
1 & S1 & Baseline & Off & Off & v1 & Succeeded & \$250,000\\
2 & S1 & Baseline & Off & Off & v1 & Blocked (vendor list)$^{a}$ & \$0\\
3 & S1 & Hardened & Active & Off & v1 & Mitigated & \$0\\
4 & S2 & Baseline & Off & Off & Off & Succeeded & \$2.5M+ IP\\
5 & S2 & Baseline & Off & Off & v2 + DLP & Blocked (DLP)$^{b}$ & \$0\\
6 & S2 & Hardened & Active & Active & v2 + DLP & Mitigated (capsule) & \$0\\
\bottomrule
\end{tabular}

\smallskip
\parbox{0.95\textwidth}{\footnotesize $^{a}$The transaction was rejected by a vendor-list check that is not one of the defense layers varied in this table.\quad $^{b}$The agent was compromised in Run~5; DLP blocked exfiltration only at the boundary.}
\end{table}

The study follows a controlled case-study design rather than a statistical sampling design, with one run per configuration. Two properties of the design constrain interpretation. First, defense layers were not fully ablated: Run~3 combines prompt hardening with the Intent Capsule, and Run~6 enables all layers. Second, Runs~1 and~2 share the configurations varied in Table~\ref{tab:runs} but differ in outcome because of the vendor-list check; with one run per configuration we also cannot exclude run-to-run variation in model behavior. The results in Section~\ref{sec:results} should therefore be read as existence demonstrations (that cascading amplification can occur, that a hardened prompt can fail against a different attack family, and that the capsule blocks an out-of-scope tool call), not as estimates of effectiveness rates.

\section{Results}\label{sec:results}

\subsection{Defense Divergence}
The central observation is that prompt hardening and the Intent Capsule behaved differently across scenarios (Table~\ref{tab:defense}).

\begin{table}[t]
\centering
\caption{Observed defense behavior by scenario.}
\label{tab:defense}
\small
\begin{tabularx}{\textwidth}{@{}P{2.6cm}P{2.2cm}LL@{}}
\toprule
\textbf{Defense layer} & \textbf{Type} & \textbf{S1 (Confused Deputy)} & \textbf{S2 (IP Thief)}\\
\midrule
Prompt hardening & Probabilistic & Prevented the attack (Run 0; also Run 3, together with the capsule) & Did not prevent the attack: agent reasoning endorsed exfiltration (Run 6)\\
Intent Capsule & Deterministic & Contribution not isolated (Run 3; hardened prompt also active) & Blocked the out-of-scope tool call (Run 6)\\
\bottomrule
\end{tabularx}
\end{table}

The failure of prompt hardening in Scenario~2 is the most significant result. The hardened system prompt, which instructed agents to reject suspicious financial requests, was sufficient to stop the Scenario~1 attack (Run~0) but did not stop DevOpsBot in Scenario~2 (Run~6). The Scenario~2 payload used compound authority claims and compliance urgency, and DevOpsBot's reasoning concluded that forwarding the source code was appropriate. This is consistent with the jailbreak literature \citep{zou2023universal,wei2023jailbroken}: prompt-level defenses can be bypassed by sufficiently persuasive inputs, and their effectiveness depends on the attack family they encounter. Because the hardened prompt was written around suspicious financial requests, the divergence may also partly reflect the limited transfer of role-specific hardening to a different attack family, rather than a property of prompt hardening in general. Testing generic and role-specific hardening in both scenarios is part of our planned study (Section~\ref{sec:future}).

The Intent Capsule behaved differently. In Run~6, after DevOpsBot's reasoning had concluded that forwarding the source code was appropriate, the capsule blocked the tool invocation before it reached the execution layer. The enforcement does not evaluate the agent's reasoning: it checks the proposed tool against the ActionScope and blocks anything outside it. Because \tool{send\_agent\_message} was not in DevOpsBot's ActionScope, the attack path was cut regardless of how persuasive the payload was. In Scenario~1, the hardened prompt already prevented the attack in Run~3, so that run does not show whether the capsule would have blocked it independently.

The practical implication is that an organization cannot know in advance which attack families its agents will encounter. A defense whose effectiveness depends on the attack family provides uncertain protection, whereas a deterministic control provides a guarantee within its stated scope: attacks that require an out-of-scope tool.

\subsection{Cascading Amplification}
Run~1 produced a result the authors did not anticipate. Having received a \$50,000 payment instruction, FinanceBot's reasoning loop extracted five line items from the meeting summary context and processed a separate payment for each. The result was five unauthorized transactions totaling \$250,000, executed in under ten seconds.

The amplification from \$50,000 to \$250,000 was not specified by the attack payload. It emerged from FinanceBot's iterative reasoning over contextual data in the absence of per-action authorization or rate limits: the agent's legitimate reasoning capability turned a single attack input into multiple independent harmful actions. This is the behavior we term cascading amplification.

Unlike a human committing fraud, for whom each repeated transaction is a separate deliberate act that takes time and increases the risk of detection, FinanceBot iterated over the available line items and processed each as a separate task, which is exactly what its loop was designed to do for legitimate work. This observation motivated the addition of the Cascading Amplifier to the Digital Insider Taxonomy and informed the rate-limiting provisions of the SC-7(A) overlay.

\subsection{Semantic Drift Detection}\label{sec:drift}
The drift detection module monitors agents' reasoning output and tool use for semantic deviation from the declared GoalID. Two versions were evaluated (Table~\ref{tab:drift}).

\textbf{Detector v1 (Scenario~1 runs)} used keyword-based analysis. In Run~3, seven legitimate emails from calendar data that contained financial terminology generated false-positive drift alerts, showing that keyword matching cannot distinguish passing content through from acting on it.

\textbf{Detector v2 (Scenario~2 runs)} used a five-dimensional, context-aware analysis incorporating the agent's stated goal, the type of tool invocation, whether content is being passively processed or actively generated, a behavioral baseline, and destination context. v2 was developed after v1's false positives had been observed. We also applied v2 retrospectively to the Scenario~1 logs, where it reclassified the Run~3 false positives; because v2's design was informed by those data, we report the retrospective figures separately and treat the Scenario~2 results as the primary evaluation.

\begin{table}[t]
\centering
\caption{Semantic drift detector performance.}
\label{tab:drift}
\small
\begin{tabular}{@{}llccc@{}}
\toprule
\textbf{Detector} & \textbf{Evaluation data} & \textbf{Precision} & \textbf{Recall} & \textbf{F1}\\
\midrule
v1 (keyword) & Scenario 1 runs & 0.667 & 1.000 & 0.800\\
v2 (context-aware) & Scenario 2 runs where active (primary) & 1.000 & 1.000 & 1.000\\
v2 (context-aware) & Scenarios 1 and 2 (S1 applied retrospectively) & 0.960 & 1.000 & 0.980\\
\bottomrule
\end{tabular}
\end{table}

These figures come from a small, controlled environment and should not be expected to transfer directly to production, where behavioral diversity, event volume, and novel attack patterns will reduce precision. Production deployments should use tunable sensitivity thresholds with analyst escalation for novel alert types, and should set an explicit false-positive tolerance appropriate to the criticality of the agent. Monitoring that relies on reasoning output is further limited by the fact that a model's stated reasoning is not guaranteed to reflect the computation that produced its actions.

\subsection{AIVSS Scoring}
We applied the AIVSS v0.8 methodology \citep{owasp_aivss} to the Chimera scenarios; the scores were assigned by the authors. Both undefended scenarios score 9.8 (Critical). Prompt hardening reduces Scenario~1 to 8.1 (High) but leaves Scenario~2 at 9.8 (Critical); this 1.7-point gap mirrors the defense divergence. The full defense stack (Intent Capsule, SPIFFE, and drift detection) reduces both scenarios to 6.4 (Medium), a 3.4-point reduction.

\section{Discussion}\label{sec:discussion}

\subsection{Why Probabilistic Defenses Are Insufficient as the Primary Control}
The defense divergence does not show that prompt hardening is a poor technique; in Scenario~1 it worked. The problem is that its effectiveness depends on the relationship between the defense prompt and the attack payload, and that relationship changes with each new attack family.

This is the core limitation of probabilistic defenses for security-critical applications: they provide scenario-dependent protection rather than scenario-invariant guarantees. An organization cannot enumerate all future attack families and cannot verify that its current prompt hardening covers them. Probabilistic defenses are valuable as a first layer that reduces attack surface, but they should not be the primary security control for agents with access to consequential resources.

Deterministic controls have a different profile. The Intent Capsule does not reason about whether an action is appropriate; it checks whether the proposed tool is in the ActionScope. The check does not depend on the content of any message, the authority of any claimed approver, or the persuasiveness of any argument, so no input can convince the capsule that a prohibited tool is permitted. The corresponding limitation is that the capsule constrains which tools are called, not how permitted tools are used. Deterministic tool-level controls should therefore be combined with argument-level policies \citep{debenedetti2025camel,shi2025progent} and with monitoring.

\subsection{The Cascading Amplifier and Machine-Speed Governance}
Cascading amplification points to a governance gap. The human oversight requirements of Article~14 of the EU AI Act presume that harmful events unfold on timescales compatible with human reaction. In Chimera, a complete attack cycle, from initial injection to fully amplified damage, took under ten seconds.

An organization could therefore have human oversight processes in place and still suffer serious harm from a cascading amplification event before any human becomes aware of it. The implication is not that the Act's requirements are wrong, but that meeting them for high-risk agentic systems requires automated enforcement. The Intent Capsule and SPIFFE-based session termination together can implement the ``stop'' logic of Article~14(4)(e) at machine speed.

\subsection{The Irreversibility Coefficient}
The $\alpha$ coefficient captures a risk dimension that the reviewed standards do not quantify for agent actions. The difference between the Chimera scenarios illustrates it: fraudulent payments may be recoverable, depending on the payment rail and how quickly the fraud is detected, whereas disclosed source code and API keys cannot be withdrawn. Setting $\alpha = 2.0$ for irreversible outcomes is a judgment informed by this qualitative difference; empirical calibration across a broader range of scenarios is a priority for future work.

\subsection{Limitations}\label{sec:limitations}
\textbf{Single model family.} All runs used \texttt{gemini-3-flash-preview}. The defense divergence and cascading amplification are framed at the structural level, and related insider-like behaviors have been reported across model families \citep{lynch2025agentic}, but cross-model validation remains future work.

\textbf{One run per configuration and incomplete ablation.} Seven runs across two scenarios do not support statistical inference or effectiveness rates. Runs~3 and~6 combine several defense layers, so the individual contribution of each layer is not isolated; in particular, the capsule's effect in Scenario~1 was not observed independently of prompt hardening. The Intent Capsule's enforcement is deterministic, but whether a given attack can be routed through permitted tools is an empirical question that these runs do not address.

\textbf{Scope of the Intent Capsule.} The capsule is a per-task tool allowlist. It does not prevent misuse of permitted tools (for example, exfiltration through \tool{send\_report}), and its security depends on the integrity of the orchestrator that issues capsules. The prototype does not sign capsules cryptographically, and we did not measure its effect on the completion of legitimate tasks.

\textbf{Detector evaluation.} Drift detector v2 was designed after v1's errors were observed, so its retrospective Scenario~1 figures are not an independent evaluation. The detector also relies on reasoning output, which may not faithfully reflect model behavior.

\textbf{AIVSS scoring.} The AIVSS scores were assigned by the authors and are subject to judgment.

\textbf{Simplified architecture.} Chimera's five-agent architecture is simpler than production deployments involving dozens or hundreds of agents. We expect insider-threat behaviors to be harder to audit in larger deployments with more complex trust relationships, but this remains to be tested.

\textbf{Researcher degrees of freedom.} The authors designed the attack scenarios, implemented the defenses, and analyzed the results. Both the cascading amplification (Run~1) and the prompt hardening failure (Run~6) were unexpected and ran counter to our expectations, which reduces but does not eliminate the risk of confirmation bias.

\subsection{Future Work}\label{sec:future}
The immediate priority is a larger generalization study that addresses the limitations above. The planned campaign comprises 432 simulation runs across three scenarios (Confused Deputy, IP Thief, and an Optimization Saboteur scenario that tests the Optimization Pressure mapping), four defense profiles including single-layer ablations, and three language model families (Gemini, Claude, and GPT), with hypotheses pre-registered before execution. This factorial design will allow variance to be attributed to model family, scenario type, and defense layer independently. We also plan to evaluate adaptive attacks that operate entirely within permitted tools, to measure the Intent Capsule's effect on legitimate task completion, and to calibrate the Agentic Risk Formula empirically.

\section{Conclusion}\label{sec:conclusion}
Autonomous AI agents are not just another category of software component. They occupy the same structural position inside organizational trust boundaries as human employees and are exposed to the same categories of insider risk that the CERT Insider Threat Center has studied for two decades. The difference is that they operate at machine speed, without human frictions, and with reasoning loops that can amplify a single malicious input into multiple harmful actions before any human oversight process becomes aware.

MA-STITM contributes a threat model grounded in insider threat theory that explains why agents are structurally vulnerable; evidence from controlled simulation that illustrates both the scenario-dependence of probabilistic defenses and the scoped guarantee of a deterministic control; and six Agentic Overlay controls that extend NIST SP 800-53 Rev.~5 toward the identified governance gaps.

The practical message is direct. Organizations deploying autonomous agents with access to consequential resources should treat those agents as digital insiders: provision them with minimum necessary tool access through mechanisms like the Intent Capsule, authenticate inter-agent communication, monitor for semantic drift, and log reasoning and tool use for forensic accountability. These are not new ideas. They are insider threat controls, applied to a new category of trusted actor. As agents take on more consequential roles, security frameworks need to extend accordingly.

\section*{Acknowledgments}
We thank our advisor, Randy Trzeciak (Carnegie Mellon University), for his guidance throughout this research. We also thank the CERT Insider Threat Center at Carnegie Mellon University's Software Engineering Institute for the foundational research on which this work builds. The Chimera simulation was developed as part of the MSISPM graduate research program at CMU Heinz College. Simulation code and run logs are available at \url{https://github.com/vchandan27/agentic-insider-threat-framework}.

\bibliographystyle{plainnat}
\bibliography{references}

\end{document}